\documentclass[10pt]{article}
\usepackage[letterpaper]{geometry}
\usepackage{hicss}
\usepackage{times}
\usepackage[none]{hyphenat}
\usepackage{url}
\usepackage{latexsym}
\usepackage{minted}
\usepackage{indentfirst}
\usepackage{graphicx}
\graphicspath{{images/}}
\usepackage[
    style=apa,
  ]{biblatex}
\usepackage{acronym}
\usepackage[ruled,vlined]{algorithm2e}
\usepackage{algorithmic}
\usepackage{amsmath,amsfonts,amssymb,mathtools}
\usepackage{booktabs}
\usepackage{caption}
\usepackage{comment}
\usepackage{tikz}
\usetikzlibrary{arrows.meta, positioning, calc}
\usepackage{url}
\usepackage{verbatim}

\usepackage{hyperref}
\hypersetup{
    colorlinks=true,
    citecolor=green,
    filecolor=black,
    linkcolor=red,
    urlcolor=blue
}
\usepackage{cleveref}

\acrodef{acpf}[ACPF]{alternating current power flow}
\acrodef{acopf}[ACOPF]{alternating current optimal power flow}
\acrodef{scacopf}[SC ACOPF]{security-constrained alternating current optimal power flow}
\acrodef{cpu}[CPU]{central processing unit}
\acrodefplural{cpu}[CPUs]{central processing units}
\acrodef{exago}[ExaGO]{Exascale Grid Optimization Toolkit}
\acrodef{gpu}[GPU]{graphical processing unit}
\acrodefplural{gpu}[GPUs]{graphical processing units}
\acrodef{gcd}[GCD]{graphics compute die}
\acrodefplural{gcd}[GCDs]{graphics compute dies}
\acrodef{hpc}[HPC]{high-performance computing}
\acrodef{mpi}[MPI]{message passing interface}
\acrodef{nlr}[NLR]{National Laboratory of the Rockies}
\acrodef{simd}[SIMD]{single-instruction multiple-data}
\acrodef{simt}[SIMT]{single-instruction multiple-thread}
\acrodef{uc}[UC]{unit commitment}
\acrodefplural{uc}[UCs]{unit commitments}
\acrodef{dduc}[DDUC]{data-driven unit commitment }
\acrodef{sc}[S.C.]{South Carolina}

\newcommand{\exago}{ExaGO\xspace}
\newcommand{\hiop}{HiOp\xspace}

\newcommand{\R}{\mathbb{R}}

\title{New Grids Need New Computing to Maintain Reliability and Resiliency}

\author{Shrirang Abhyankar \\
 {\small Pacific Northwest National Laboratory} \\
 {\underline{ shri@pnnl.gov}} \\ \\
 Christopher Oehmen \\
 {\small Pacific Northwest National Laboratory} \\
 {\underline{ christopher.oehmen@pnnl.gov}}  \\ \\
  Matthew Reynolds \\
 {\small National Laboratory of the Rockies} \\
 {\underline{ mreynold@nrel.gov} } \\ \\
 Orestis Vasios \\
 {\small Pacific Northwest National Laboratory} \\
 {\underline{ orestis.vasios@pnnl.gov}} \\
\And
 Nai-Yuan Chiang \\
 {\small Lawrence Livermore National Laboratory} \\
 {\underline{ chiang7@llnl.gov} } \\ \\
 Slaven Peles\\
 {\small Oak Ridge National Laboratory} \\
 {\underline{peless@ornl.gov} } \\ \\
 Philip Roth\\
 {\small Oak Ridge National Laboratory} \\
 {\underline{rothpc@ornl.gov} } \\ \\
 Jingyi Wang \\
 {\small Lawrence Livermore National Laboratory} \\
 {\underline{ wang125@llnl.gov} } \\ 
\And
  Nicholson Koukpaizan\\
 {\small Oak Ridge National Laboratory} \\
 {\underline{nkouk@ornl.gov} } \\ \\
 Meghana Ramesh \\
 {\small Pacific Northwest National Laboratory} \\
 {\underline{ meghana.ramesh@pnnl.gov}} \\ \\
Ignas Satkauskas \\
 {\small National Laboratory of the Rockies} \\
 {\underline{ignas.satkauskas@nrel.gov} } \\ \\
}

\date{}

\begin{document}
\maketitle
\begin{abstract}
Increased demand for electrical power, addition of nondispatchable generation and fast ramping loads, imminent retirement of large generation units, and more frequent and severe weather events make grid operations more complex and require better analysis tools. To address these growing challenges we developed scalable computational capability for stochastic economic dispatch that can be deployed on hardware ranging from laptops to the most powerful supercomputers. We demonstrate this capability by performing stochastic economic dispatch analysis for a 10,000-bus grid with respect to over 130,000 operating scenarios, including both contingencies and nondispatchable generation uncertainties, in under 20 minutes. We describe different aspects of this endeavor including model formulation, data generation, solution algorithm, scalability, and validation. 
\end{abstract}

\subsubsection*{Keywords:}

AC Optimal Power Flow, Uncertainty, Contingencies, Parallel Computation, Scalability

\section{Introduction}

The US electric power grid faces growing planning complexity driven by several converging challenges: (i) rising demand for electrical energy; (ii) the addition of nondispatchable generation resources and fast-ramping loads, such as data centers, which introduce more uncertainty in grid planning; (iii) the imminent retirement of large conventional generation units providing inertia that grid operators have historically relied upon to maintain reliability; and (iv) the imperative to keep electrical energy affordable for consumers and industries. To address these often conflicting priorities and mitigate disruptions before they cause cascading failures, grid planners and operators rely on optimization tools to plan and operate the grid in a reliable, cost-effective manner. The foundational bedrock for this analysis has been the \ac{acopf} \parencite{Tinney1968,Carpentier1979,Cain2012}.


Over the years, optimal power flow analysis has been extended to include stochasticity \parencite{Yong2000, Luo2018}, $N-1$ security constraints \parencite{Capitanescu2008, Capitanescu2011}, multi-period formulations \parencite{Schanen2018, Fuchs2017}, and additional modeling complexities \parencite{Farivar2013, Lubin2019}. On the deterministic side, considerable effort has been devoted to improving the scalability of single-period \ac{scacopf} through parallelization \parencite{petra2021solving, dandurand2018, zuluaga2021, kardos2020, gholami2023}. The stochastic \ac{acopf} problem has similarly attracted considerable research attention \parencite{giraldo_probabilistic_2019, usman_novel_2023}, yet reported results are typically limited to systems with fewer than 1,000 buses. Few approaches address stochasticity and security constraints simultaneously. To our knowledge, \textcite{alizadeh_envisioning_2022} present the only recent work to combine the two, though their largest analysis was limited to a 60-bus network. 

To the best of our knowledge none of the stochastic \ac{scacopf} implementations are portable to modern heterogeneous hardware. Of the top ten most powerful supercomputers in the world, nine of them have more than 95\% of their compute power in \acp{gpu} \parencite{top500_2026}. To take advantage of these resources, grid model evaluations and optimization algorithms need to be cast in terms of \ac{simt} parallelism.

In this paper we present first stochastic economic dispatch computation on an exascale supercomputer and provide an overview of the research that had led to that milestone. The main contributions include:
\begin{itemize}
    \item Stochastic \ac{scacopf} method that can handle interconnection-scale grids and thousands of contingencies and operational scenarios.
    \item Fully scalable implementation that can run on hardware ranging from laptops to the largest supercomputer, using efficiently all computing resources, including \acp{gpu} when available.
    \item Demonstration of stochastic \ac{scacopf} analysis for a 10,000-bus grid with over 130,000 contingency-scenario pairs within less than 20 min.
\end{itemize}



In \cref{sec:model} we present a generalized formulation of the stochastic \ac{scacopf}. An overview of research 
to enable parallel stochastic \ac{scacopf} computations at massive scale is presented in \cref{sec:solution}. Composing stochastic generation and contingency scenarios using variable wind generation as the driver of uncertainty is presented in \cref{sec:scenario}. Section \ref{sec:results} delves into the performance and scaling properties of our approach. Verification of the results with respect to commercial tools is presented in \cref{sec:validation}. Finally, the summary of the results and  the next steps are laid out in \cref{sec:summary}.

\section{Stochastic Security-Constrained AC Optimal Power Flow Formulation}
\label{sec:model}

We formulate the stochastic \ac{scacopf} as:
\begin{subequations}
\label{eq:sopflow}    
\begin{align}
\centering
\min_{x_{s,c}}&\sum_{s \in \mathcal{S}}\pi_s \sum_{c \in \mathcal{C}}f(x_{s,c})  \label{eq:sopflow_objective}\\
\text{s.t.}~~ &g(x_{s,c}) = 0,                              \\
&~h(x_{s,c}) \le 0,                            \\
x^- & \le x_{s,c} \le x^+,                     \\
\Delta_{s,c}^{-} & \le x_{s,c} - x_{0,0} \le \Delta_{s,c}^{+},~ \forall s \in S, \forall c \in C,
\label{eq:sopflow_end}
\end{align}
\end{subequations}
where optimization variables $x_{s,c} \in \mathbb{R}^n$ are bus voltages and generator power injections, and $x^+,x^- \in \R^n$ are their respective bounds. Indices $c \in \mathcal{C}$ denote contingencies, and indices $s \in \mathcal{S}$ uncertain power generation scenarios. Contingency $c=0$ denotes the no-contingency state or current state of the system. Scenario $s=0$ represents the current non-dispatchable generation state. Each stochastic scenario $s$ has an associated weight $\pi_s$ describing its probability \textit{and} importance. Function $f: \R^n \to R$ is the dispatch cost, function $g:\R^n \to \R^{m_e}$ represents power balance residuals, and function $h:\R^n \to \R^{m_i}$ represents line thermal limits, where $m_e$ and $m_i$ are numbers of equality and inequality constraints, respectively. Bounds $\Delta_{s,c}^{-}, \Delta_{s,c}^{+} \in \R^n$ represent dispatchable generation ramping constraints. Power injections from fast ramping units, such as hydro, have large values in $\Delta_{s,c}^{+}$, while the corresponding values for power injections from slow units, such as coal, are significantly smaller. For all other optimization variables corresponding elements of $\Delta_{s,c}^{-}$ are $-\infty$ and elements of $\Delta_{s,c}^{+}$ are $\infty$.

The overall objective of the stochastic \ac{scacopf} problem is to find the optimal dispatch such that for any contingency $c$ and any scenario $s$, the system will operate reliably within its limits. The computational complexity of such problem is $O(n \times |S| \times |C|)$, suggesting that even for relatively small grid models the computational cost may require \ac{hpc} resources.

Each scenario-contingency pair $(s,c)$ is modeled using the standard \ac{acopf} formulation -- without simplifying approximations -- using power balance model for equality constraints and voltages expressed in polar coordinates. 
All scenario-contingency pairs are coupled only to the base case (0,0) through (\ref{eq:sopflow_end}). This equation constrains the recourse action for each $(s,c)$ to within a given range $\left[\Delta_{s,c}^{-},\Delta_{s,c}^{+}\right]$.

The stochastic \ac{scacopf} is implemented in the grid optimization toolkit \exago \parencite{exago_manual}, using \hiop optimization suite~\parencite{hiop_techrep} as its primary computational engine. \exago and \hiop are both publicly available with permissive open source licenses.

\section{Solution Approach}
\label{sec:solution}

To solve the problem efficiently in parallel, we first introduce a relaxation where we replace \eqref{eq:sopflow_objective} with
\begin{equation}
    \min_{x_{0,0}} \Big[\pi_0 f(x_{0,0}) + \sum_{s \in \mathcal{S} \setminus 0}\pi_s \sum_{c \in \mathcal{C} \setminus 0} 
    \min_{x_{s,c}} f(x_{s,c}) \Big]. \nonumber
\end{equation}
This allows us to decompose \eqref{eq:sopflow} into a two-stage stochastic optimization problem with the first stage given as
\begin{subequations}
\label{eq:first_stage}    
\begin{align}
\centering
\min_{x_{0,0}} & \Big[\pi_0 f(x_{0,0}) + \sum_{s \in \mathcal{S} \setminus 0}\pi_s \sum_{c \in \mathcal{C} \setminus 0} r_{s,c} (x_{0,0}) \Big], \label{eq:1ststage_start}\\
\text{s.t.}~~& g(x_{0,0}) = 0,                              \\
&h(x_{0,0}) \le 0,                            \\
x^- & \le x_{0,0} \le x^+,                     \label{eq:1ststage_end}
\end{align}
\end{subequations}
where $r_{s,c}$ is the recourse or value function for each scenario $s \neq 0$ and contingency $c \neq 0$, obtained by solving the second-stage problems
\begin{subequations}
\label{eq:recourse}
\begin{align}
\centering
r_{s,c}(x_{0,0}) &  = 
\min_{x_{s,c}}  f (x_{s,c}),  \label{eq:2ndstage_start}\\
\text{s.t.}~ &~g(x_{s,c}) = 0,        \\
&~h(x_{s,c}) \le 0,                   \\
x^- & \le  x_{s,c} \le x^+,           \\
\Delta_{s,c}^{-} & \le  x_{s,c} - x_{0,0} \le \Delta_{s,c}^{+}. \label{eq:2ndstage_end}
\end{align} 
\end{subequations}
Second-stage problems \eqref{eq:recourse} are not coupled to each other and can be solved in parallel, asynchronously. Solving \eqref{eq:first_stage} requires gradient information of $r_{s,c}(x)$ to be supplied, however $r_{s,c}(x)$ is not an analytic function and its derivatives are typically ill-defined. 
To address this, we design an iterative sequential quadratic programming algorithm that approximates $r_{s,c}(x)$ locally with a quadratic model by evaluating its function value and subgradient. 
Here, we use the Clarke general subdifferential, denoted as $\partial f(x)$ for function $f$ that is not always continuously differentiable \parencite{clarke1983}. 
At each iteration $k$, the algorithm approximates function $r_{s,c}(x)$ in \eqref{eq:1ststage_start} with the quadratic model 
\begin{align}
\centering
r_{s,c}^k(x) &= r_{s,c}(x_{0,0}^k) + \xi_k^T (x - x_{0,0}^k) + \nonumber \\ 
       &+ \frac{1}{2} (x - x_{0,0}^k)^T B_k (x - x_{0,0}^k),
\label{eq:sqp_sub}
\end{align}
where $x_{0,0}^k \in \mathbb{R}^n$ is the estimated value of $x_{0,0}$ at iteration $k$, and $\xi_k \in \partial r_{s,c}(x_{0,0}^k)$ is a subgradient of the function $r_{s,c}(x)$ at $x_{0,0}^k$. The Hessian matrix $B_k \in \mathbb{R}^{n \times n}$ is symmetric positive definite and it is constructed so it enforces a descent direction for $r_{s,c}$. 
The optimization problem to be solved at iteration $k$ is \eqref{eq:first_stage} with \eqref{eq:sqp_sub} replacing $r_{s,c}(x)$, whose  solution is denoted as $x_{0,0}^{k+1}$. 

While $B_k$ can be updated in many ways including the quasi-Newton approach \parencite{Nocedal_book}, we adopt a trust-region type update rule based on how accurate the approximation $r_{s,c}^k$ is to $r_{s,c}$ at the next iterate $x^{k+1}$, where $x^{k+1}=x^k+d^k$ and $d^k$ is the step taken at $x_k$. 
Specifically, when 
$$
    r_{s,c}(x_{0,0}^k)-r_{s,c}(x_{0,0}^{k+1}) < \eta\big[ -\xi_k^T d^k - \frac{1}{2} (d^k)^T B_k d^k \big],
$$
where $\eta \in (0,1)$ is a predetermined algorithmic parameter, $B_k$ is updated so that $d_k^T B_k d_k$ is larger. For instance, if $B_k = b_k I$, where $I$ is the identity matrix. Then, we can use $B_{k+1} = b_{k+1} I$ with $b_{k+1}>b_k$. 

We note that the coupling between $x_{s,c}$ and $x_{0,0}$ in \eqref{eq:recourse}  exists in the constraints, which allows us to compute a subgradient of the value function $r_{s,c}$ using the Lagrange multipliers to the second-stage problems~\eqref{eq:recourse}. If slack variables and quadratic penalty of the constraints are used to approximately solve \eqref{eq:recourse}, then one can have analytic expressions for a subgradient of $r_{s,c}$. These steps are outlined in \cref{alg:1}. A more detailed Algorithm description and its convergence analysis can be found in \textcite{wang2022,wang2023adaptive}.
\begin{algorithm}
\caption{Optimization algorithm with recourse approximation}\label{alg:1}
\begin{algorithmic}
\STATE Initialize $x_{0,0}^0$ and  $B_0$;
\STATE $k:=0$\;
  \WHILE{Stopping criteria not reached}
        \STATE Solve \eqref{eq:recourse} at $x_{0,0}^k$ for each $s$ and $c$\;
        \STATE Evaluate $\xi_k$, update $B_k$ and compute $r_{s,c}^k$ in \eqref{eq:sqp_sub}\;
        \STATE Substitute $r_{s,c}^k$ in \eqref{eq:1ststage_start} and solve \eqref{eq:first_stage}\;
        \STATE Check the stopping criteria
        \STATE $k := k+1$\;
  \ENDWHILE
\end{algorithmic}
\end{algorithm}

Through this decomposition, the second-stage problems \eqref{eq:recourse} are solved in parallel through a \ac{mpi} implementation. The processors are divided into a master rank and a number of evaluator ranks (workers). The master rank is responsible for the distribution and assembly of the subproblems as well as the solution of the first-stage problem with approximation, while each evaluator rank solves the second-stage problems assigned to it by the master rank. 
As evident in \eqref{eq:recourse}, second-stage problems may have different constraints and, consequently, different computation time. Therefore, they are indexed to be tracked and organized in an asynchronous manner to improve efficiency. 

The stochastic \ac{scacopf} problem \eqref{eq:sopflow} is assembled by \exago's SOPFLOW module and can be solved directly (for smaller cases) or using the two-stage decomposition method described in \cref{alg:1}. The latter is implemented in \hiop's PriDec module through a master–worker parallelization technique, with nonblocking noncollective communication for efficiency \parencite{wang2021}. 

\exago allows for each problem \eqref{eq:recourse} to be evaluated in a fine-grain parallel fashion on a \ac{gpu} \parencite{exago_gpu}, and solved using the \hiop's Mixed Dense-Sparse (MDS) algorithm \parencite{peles2026hiop}. Both \exago and \hiop are built on top of portability libraries RAJA and Umpire \parencite{beckingsale2019raja,beckingsale2020umpire} that enable the same code to run on \acp{cpu} and \acp{gpu} alike.

\section{Scenario Generation}\label{sec:scenario}

For our demonstration, we used synthetic 10,000-bus Western US grid model \parencite{birchfield2018wecc} and augmented it with an uncertainty model for nondispatchable wind generation.
We replaced existing wind power data in that model with data from \ac{nlr}’s WIND Toolkit \parencite{draxl2015wind, king2014validation}. 
This data set provides seven years of numerical weather prediction (NWP) data with 5-minute temporal and 2\,km$\times$2\,km spatial resolution, which we used to build synthetic wind farms on the selected test system. Subsequently, data from synthetic wind farms were split into actuals (i.e., actual wind power generated) and scenario data sets (data used to build uncertainty sets describing potential wind power generation). Using this approach, scenarios can be built using probabilistic methods \parencite{staid2017generating} or analog forecasting-based methods \parencite{alessandrini2015novel,reynolds2020scenario} alike.

\begin{figure}[htbp]
\centering
\begin{tikzpicture}[
  imgnode/.style={inner sep=0pt, outer sep=0pt},
  arr/.style={-{Stealth[length=8pt, width=6pt]}, line width=2pt, color=blue}
]

\node[imgnode] (A)
  {\includegraphics[height=0.46\linewidth]{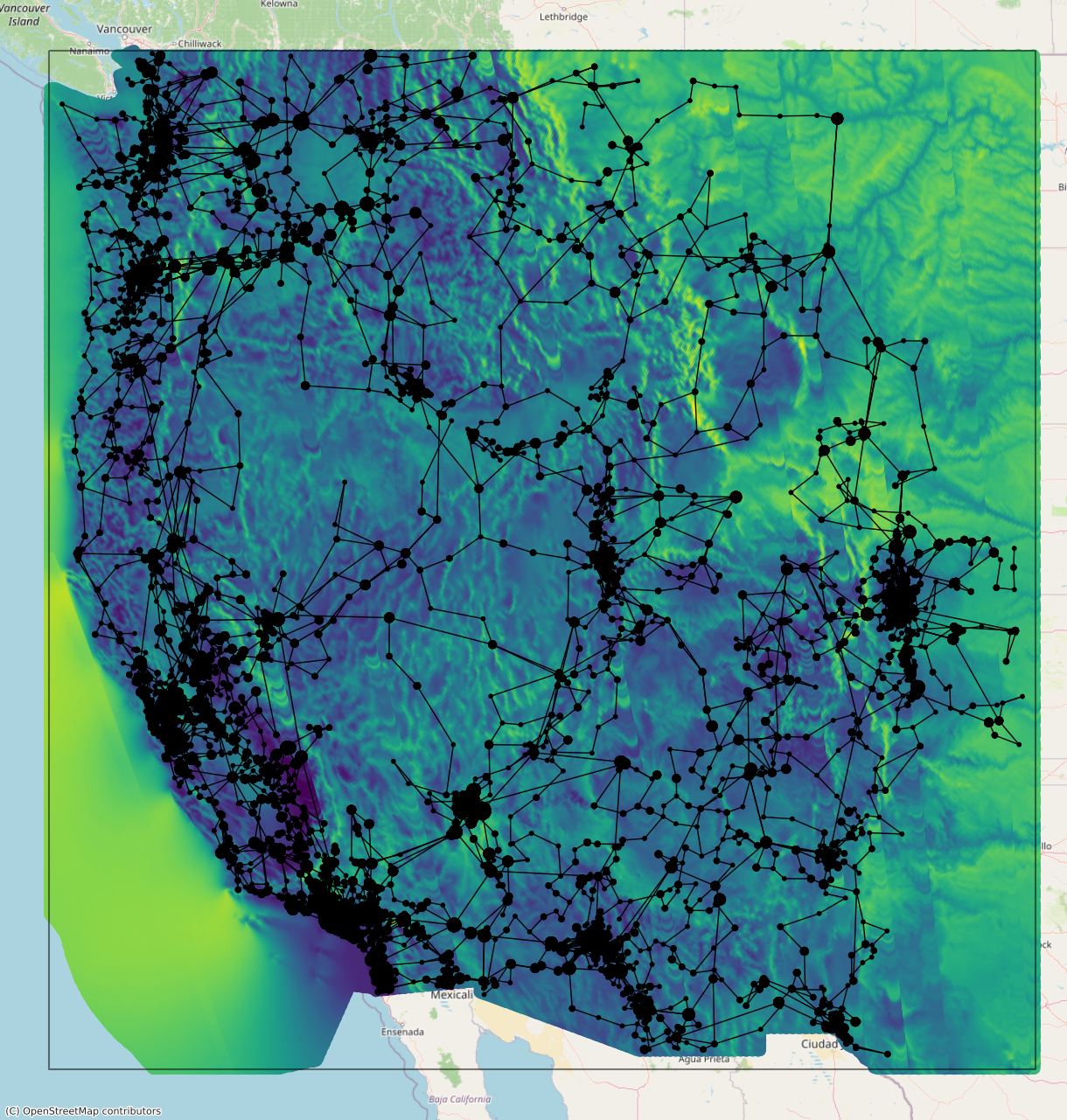}};

\node[imgnode, right=0.3cm of A] (B)
  {\includegraphics[height=0.46\linewidth]{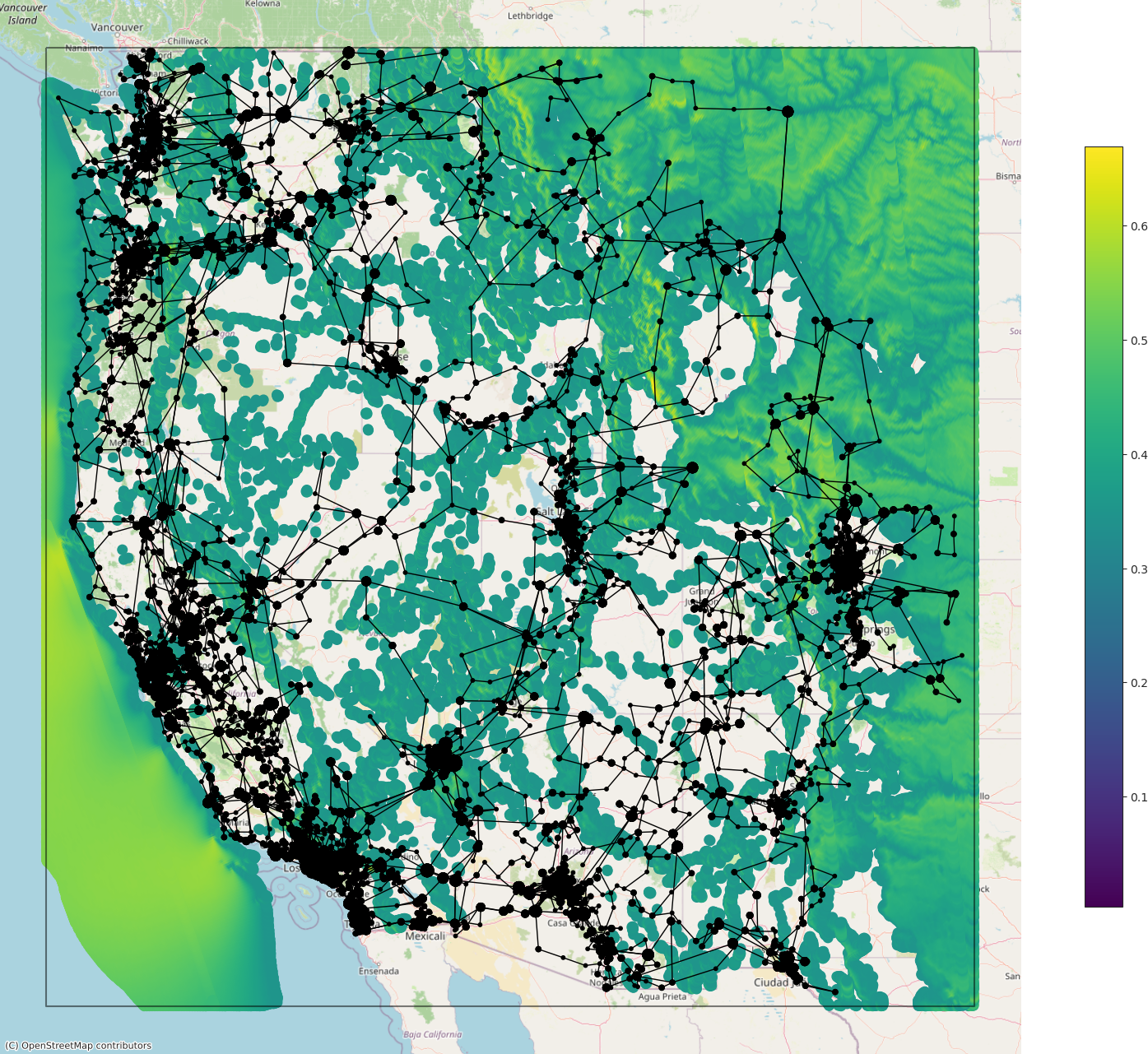}};

\node[imgnode, below=0.3cm of B] (C)
  {\includegraphics[height=0.46\linewidth]{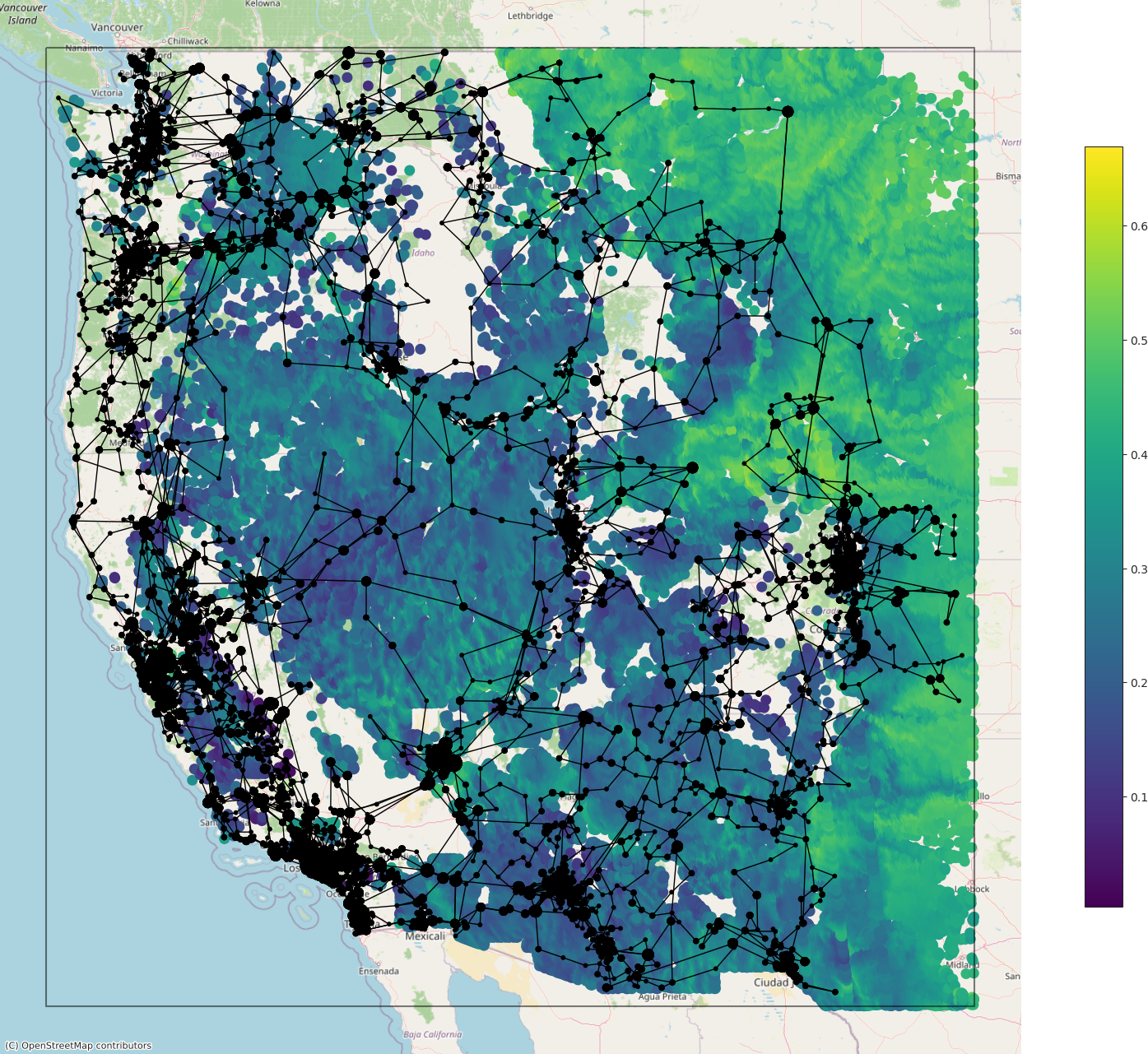}};

\node[imgnode, left=0.3cm of C] (D)
{\includegraphics[height=0.46\linewidth]{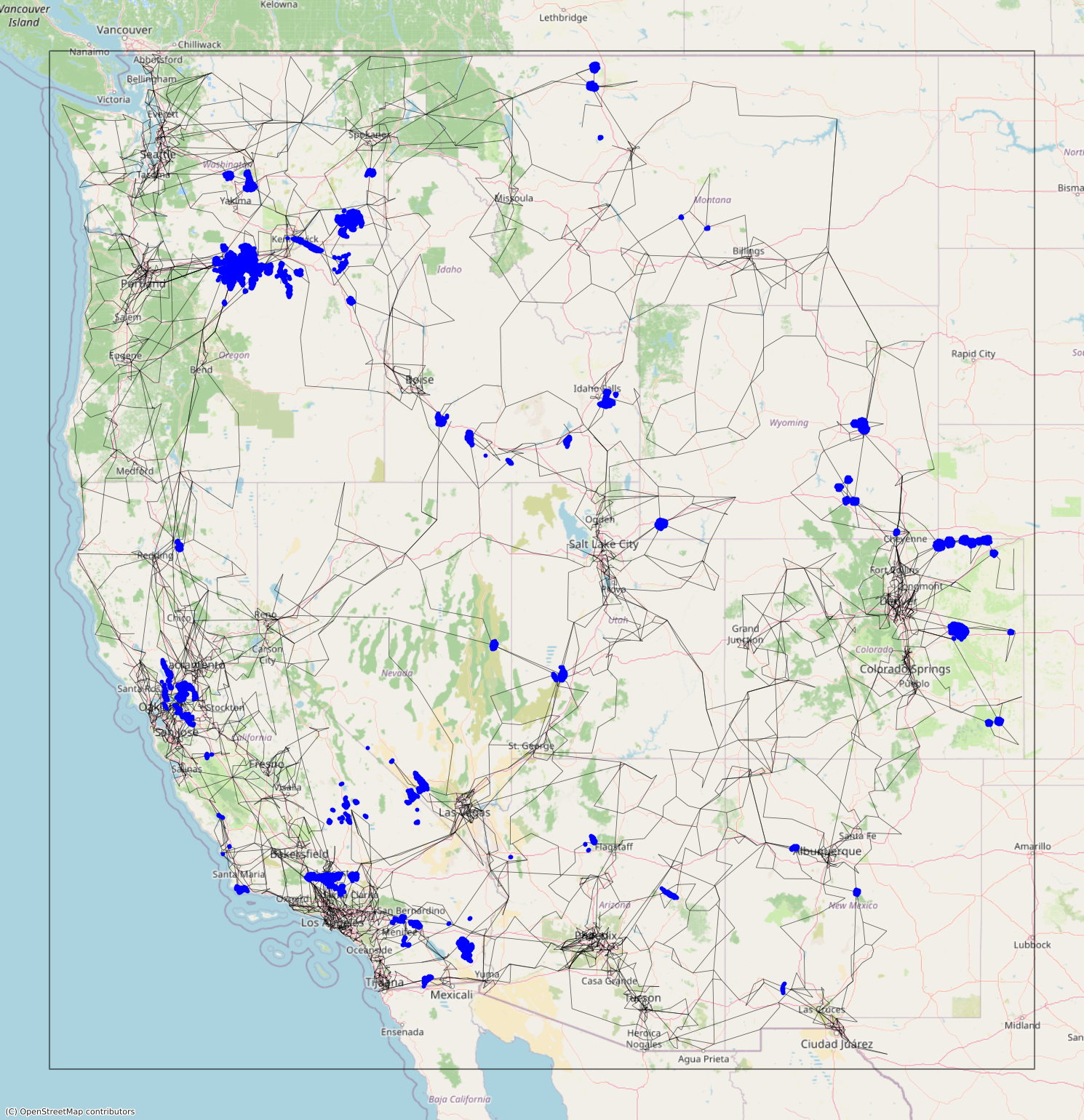}};

\draw[arr] (A.east) -- (B.west);
\draw[arr] ([xshift=-0.4cm]B.south) -- ([xshift=-0.4cm]C.north);
\draw[arr] (C.west) -- (D.east);

\end{tikzpicture}
\caption{Illustration of the workflow for building synthetic wind farms on Western US test grid model (ACTIVSg10k). Clockwise from upper left: geographic overlay with capacity factors, threshold by capacity factor, apply exclusions, select sites for wind plants.}
\label{fig:sg1_p}
\end{figure}

The approach to building synthetic wind farms is straightforward and displayed in Figure \ref{fig:sg1_p}. The buildout steps for the Western US grid model were performed using flagship \ac{nlr} datasets, i.e., the WIND Toolkit, the National Solar Radiation Database, and the Annual Technology Baseline, and the modeling frameworks reV and SAM. The reV model \parencite{maclaurin1029rev} is a detailed spatio-temporal tool that allows users to model renewable energy generation, capacity, and cost based on geospatial location within continental US.  


Given the geographic footprint of the Western US grid model and SAM-reV generated data for that area, the first step was to threshold the area using a lower bound on the capacity factor, only selecting areas with enough potential to build. Next, exclusions such as protected and urban zones were removed from the selected areas. Once we selected a subset of the geographic footprint that could be built upon, the subset was divided into areas based on wind farm location in the test system and sites were selected to place the desired wind turbine technologies. Given the format of WIND Toolkit data and associated power curves for the wind turbines, each synthetic wind farm now has 7 years of generation data that can be used as input into \exago.

The final step of the scenario generation process was to build scenarios from data associated with the synthetic wind farms. Our approach, described in detail in \textcite{reynolds2020scenario}, divided the 7 years of wind power generation data into 6 years of data to be used as historical data and 1 year to be used as actual data. Data points from the 6 years of historical timeseries data were subsequently divided into bins based on total power generated by renewables on the test system. Given the state of wind power generation on a test system, our approach computed the total power generated by wind on the test grid, chose a bin of historical data, and selected scenarios from the bin using either a sampling-based approach \parencite{panda2021data}. We remark that scenarios selected most likely had different power states than what existed on the test system. To make the selected timeseries data useful as a scenario set, deviations from persistence forecast for the selected scenarios were computed and applied to the current state of the wind power on the test system, ensuring that the resulting scenarios obeyed zero generation and rated generation constraints. Also, we note that these binning strategies for selecting timeseries data for scenario creation can be further improved by using, for example, learning-based methods as recently proposed by \textcite{zhao2023benefits}.

\section{Numerical Experiments}\label{sec:results}


\subsection{Test case description}

\begin{figure}[!htpb]
  \centering
  \includegraphics[scale=0.25]{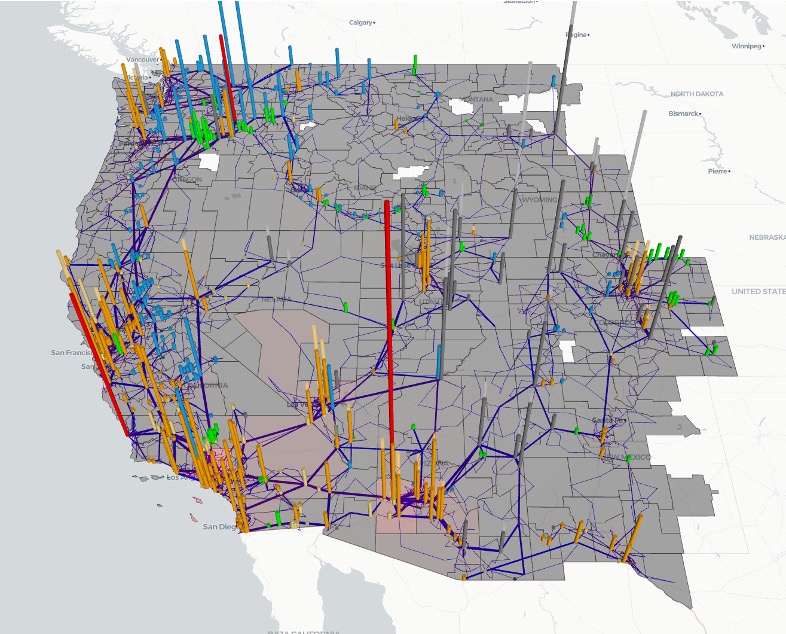}
  \caption{Synthetic 10,000-bus Western US grid model topology displaying generation (bars), network, and load (heatmap)}
  \label{fig:wecc}
\end{figure}

The synthetic Western US grid model used for the analysis has 10,000 buses close to 4,000 generators, and 17,000 transmission lines. Visualization of this model in \exago including generation (bars), network, and load (heatmap) is shown in \cref{fig:wecc}. We generated $N-1$ contingencies for this problem by outaging transmission lines and generators. Wind generation scenarios were created from the WIND toolkit data, as described in section \ref{sec:scenario}, representing different wind generation patterns in the Western US grid model.

\subsection{Frontier Supercomputer}

The computations were performed on the Oak Ridge Leadership Computing
Facility's (OLCF's) Frontier, the world's first official exascale
computer~(\cite{atchley2023frontier}).  Frontier is a Hewlett Packard
Enterprises Cray EX system with over 9800 compute nodes, each with four Advanced Micro Devices (AMD) MI250X \acp{gpu} and 512 GiB
of \ac{gpu} memory. Each \ac{gpu} contains two \acp{gcd} that are treated as distinct \acp{gpu} by the AMD \ac{gpu} driver software, so the user perceives eight \acp{gpu} per node.

The performance assessment of the stochastic \ac{scacopf} was divided into two stages: (a) up to 128 nodes of Frontier, and (b) 1024 nodes and beyond.

\subsection{Scalability up to 128 nodes}

Our preliminary performance assessment runs were on Frontier supercomputer using up to 128 nodes.  Following OLCF's recommendations, we used 8~processes (\ac{mpi} ranks) per node for both weak and strong scaling studies.


\textbf{Weak scaling.} Table \ref{tab:weak_scaling_128} presents the performance of the stochastic \ac{scacopf} on up to 128 nodes of Frontier. These weak scaling results are obtained by increasing the number of subproblems (number of scenarios $\times$ number of contingencies) with the number of processors (ranks). 

\begin{table}[!htbp]
 \small 
 \centering
    \caption{Weak scaling on Frontier up to 128 nodes}
    \label{tab:weak_scaling_128}
\begin{tabular}{r|r|r|r|c}
\toprule
nodes & ranks & subproblems & time (s) & efficiency \\ \midrule
4 & 32 & 32 & 234 & 1.0 \\ 
8 & 64 & 64 & 236 & 0.99 \\ 
16 & 128 & 128 & 238 & 0.98 \\ 
32 & 256 & 256 & 239 & 0.98 \\ 
64 & 512 & 512 & 247 & 0.94 \\ 
128 &1024 & 1024 & 277 & 0.84 \\ \bottomrule
\end{tabular}
\end{table}

\begin{figure}[!htbp]
  \begin{centering}
  \includegraphics[scale=0.6, trim={0.5cm 0.4cm 0.4cm 0.3cm}, clip]{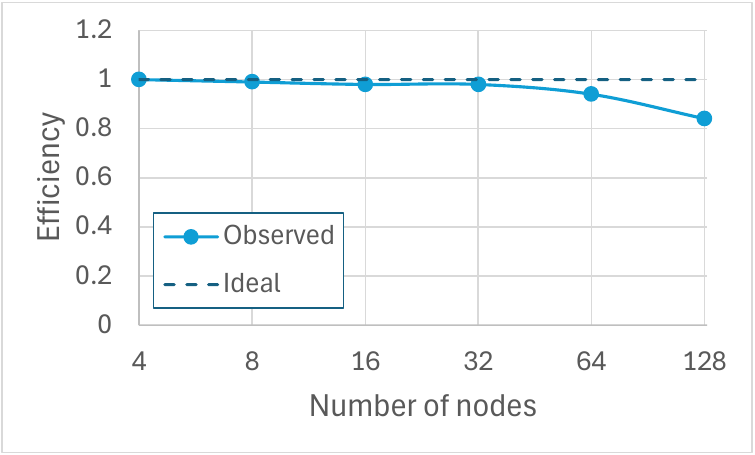}
  \caption{Weak scaling on Frontier up to 128 nodes, one subproblem per GCD/rank}
  \label{fig:weak_scaling_128}
  \end{centering}
\end{figure}

For these runs, we fixed the number of wind generation scenarios to $4$ and varied the number of contingencies. The weak scaling efficiency, defined as the ratio of the execution time on N ranks to execution time on 32 ranks, is shown in figure \ref{fig:weak_scaling_128}. The weak scaling results show good efficiency on up to 64 ranks and then a declining trend which could be due to communication overhead or a contingency that takes longer to solve.


\textbf{Strong scaling.} For the strong scaling performance assessment, the number of scenarios were fixed to $4$ and the number of contingencies to $256$, yielding $1024$ subproblems for the stochastic \ac{scacopf} problem. Table \ref{tab:strong_scaling_128} shows the strong scaling performance summary from 8 nodes to up to 128 nodes of Frontier. 

\begin{table}[!h]
  \small
  \centering
    \caption{Strong scaling on Frontier from 8 to 128 nodes}
    \label{tab:strong_scaling_128}
\begin{tabular}{r|r|r|r|r}
\toprule 
nodes & ranks & subproblems & time (s) & efficiency \\ \midrule
8 & 64 & 1024 & 3470 & 1.00 \\ 
16 & 128 & 1024& 1850 & 0.94 \\ 
32 & 256 & 1024 & 1030 & 0.84 \\ 
64 & 512 & 1024 & 636 & 0.68 \\ 
128 & 1024 & 1024 & 277 & 0.78 \\ \bottomrule
\end{tabular}
\end{table}

\begin{figure}[htpb]
  \centering
  \begin{tabular}{c}
  \includegraphics[scale=0.6, trim={0.5cm 0.4cm 0.4cm 0.3cm}, clip]{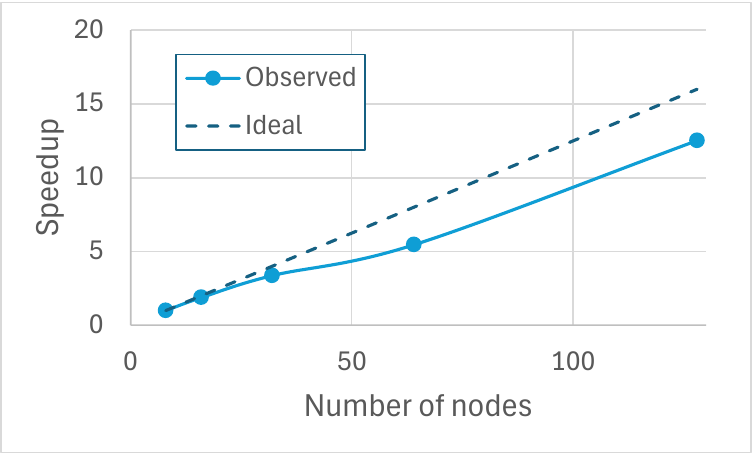} \\
  \end{tabular}

  \caption{Strong scaling on Frontier from 8 (16 subproblem per rank) to 128 (1 subproblem per rank) nodes}
  \label{fig:strong_scaling_128}
\end{figure}

Figure \ref{fig:strong_scaling_128} shows the speed-up obtained compared to the ideal speed-up, which shows reasonable increase in performance up to 128 nodes.

\subsection{Exascale benchmarks}

Next, we performed several extreme-scale runs of the stochastic \ac{scacopf} problem on up to 8,192 nodes of Frontier. We again used 8~\ac{mpi} ranks per node yielding a maximum of 65,536 \ac{mpi} processes, and conducted both weak and strong scaling studies. The focus here was on solving as many subproblems as possible in the shortest amount of time rather than computational efficiency.

Often, running simulations at larger scales exposes problems that
are not evident at smaller scales.
In our case, when we attempted runs at the 1,000- to 2,000-node scale, the program
would exhibit poor performance with large variability or would hang
(i.e., no longer make progress). We diagnosed the problem to the part of
the \hiop implementation that transfers work assignments and results between
the first- and second-stage \ac{mpi} ranks.  The initial implementation used non-blocking
\ac{mpi} sends and receives in a reasonable way but failed to ``complete'' the
non-blocking operations, causing the Frontier \ac{mpi} library to run out of resources for tracking
not-yet-completed \ac{mpi} non-blocking operations.  Once we modified \hiop to
limit the number of incomplete non-blocking operations at any given time, we were able to scale our runs to nearly
the entire size of Frontier with less performance variability
between runs.

\begin{figure}[!htpb]
    \centering
    \begin{tabular}{c}
    \includegraphics[scale=0.6, trim={0.5cm 0.4cm 0.4cm 0.3cm}, clip]{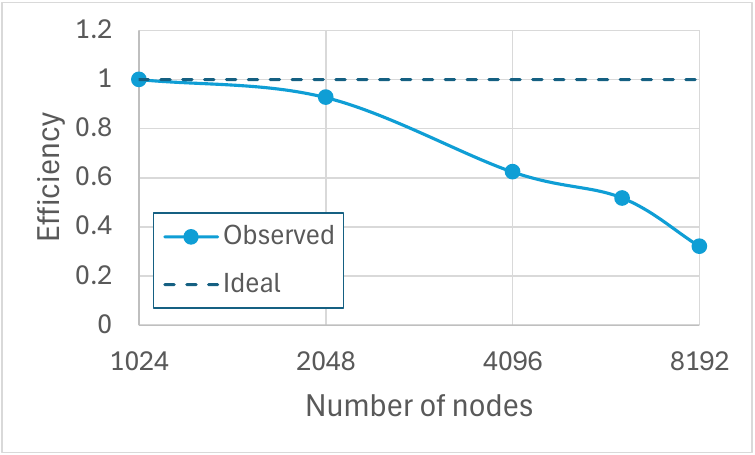}\\
    \end{tabular}

    \caption{Weak scaling results for the 10,000 bus system on Frontier from 1024 to 8192 nodes, one subproblem per rank}
    \label{fig:weakscaling}
\end{figure}

\textbf{Weak scaling.} Weak scaling was explored by fixing the number of weather scenarios at $8$ while varying the number of contingencies from $1024$ to $8192$. Results of weak scaling are given in Table \ref{tab:weak_scaling_1024} and Figure \ref{fig:weakscaling}. 

\begin{table}[htbp]
 \centering
 \small
    \caption{Weak scaling on Frontier from 1024 to 8192 nodes}
    \label{tab:weak_scaling_1024}
\begin{tabular}{c|r|r|c}
\toprule
nodes & ranks & subproblems & time (s) \\ \midrule
1024 & 8192  & 8192  & 249.6 \\ 
2048 & 16384 & 16384 & 269.4 \\ 
4096 & 32768 & 32768 & 400.5 \\ 
6144 & 49152 & 49152 & 482.2 \\ 
8192 & 65536 & 65536 & 780.1 \\ \bottomrule
\end{tabular}
\end{table}

\begin{figure}[htpb]
    \centering
    \begin{tabular}{c}
    \includegraphics[scale=0.6, trim={0.5cm 0.4cm 0.4cm 0.3cm}, clip]{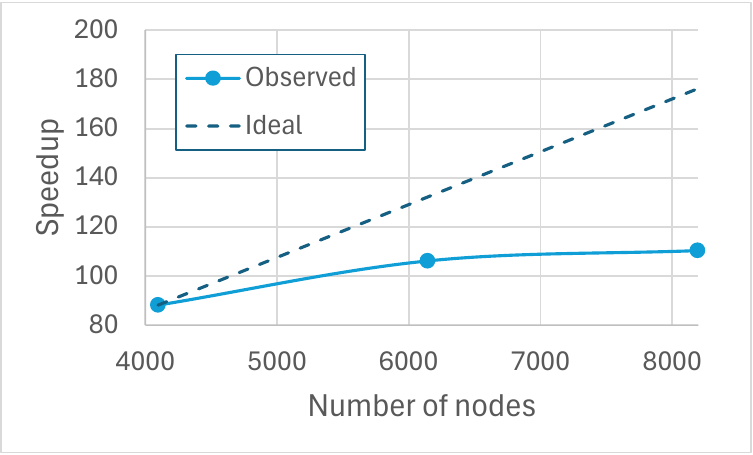}\\
    \end{tabular}
    \caption{Strong scaling results for the 10,000 bus system on Frontier from 4046 (four subproblems per rank) to 8192 (two subproblems per rank) nodes}
    \label{fig:strongscaling}
\end{figure}

\textbf{Strong scaling.} Strong scaling runs used $16$ weather scenarios and $8192$ contingencies on a varying number of nodes and GCDs. Strong scaling results are presented in Table \ref{tab:strong_scaling_1024} and Figure \ref{fig:strongscaling}.
\begin{table}[htbp]
 \centering
 \small
    \caption{Strong scaling on Frontier from 1024 to 8192 nodes.}
    \label{tab:strong_scaling_1024}
\begin{tabular}{c|c|c|c}
\toprule
nodes & ranks & subproblems & Time (sec) \\ \midrule
4096 & 32768 & 131072 & 1487\\ 
6144 & 49152 & 131072 & 1235  \\
8192 & 65536 & 131072 & 1188  \\ \bottomrule
\end{tabular}
\end{table}

One of the challenging elements to deal with at such large processor numbers is the severe skewedness of the run times for individual scenario/contingency. Optimization and solver tasks that require a large number of iterations and/or long run time easily arise from severe contingencies that push the state of the system far from its initial state, which results in a larger number of iterations to a converged solution and hence longer execution times.  This introduces additional long run time tasks for larger node counts than are present for lower node counts. Specifically, for weak scaling, this is exacerbated by our use of one \ac{mpi} rank per scenario/contingency. \hiop-PriDec's decomposition solver can partially mitigate this adverse behaviour through its asynchronous task scheduler as the number of subproblems per \ac{mpi} rank increases. We leave further evaluation of the large-scale performance of this asynchronous execution as future work.

\section{Verification of the results}\label{sec:validation}

The results of the stochastic \ac{scacopf} for a smaller problem (fewer scenarios and contingencies) were compared with a commercial software\footnote{PowerWorld \textcite{powerworld} software was used for the comparison}. For the validation, we realized that the commercial software is incapable of incorporating both stochastic and security constraints simultaneously. It can only provide deterministic solution with security constraints, i.e., \ac{scacopf}. Thus, an exact comparison of the stochastic \ac{scacopf} as presented in this paper could not be done. So, we resorted to using \ac{scacopf} solutions from the commercial solver for individual scenarios as a basis for comparison. Several \ac{scacopf} solutions were created each with a different wind generation scenario. 


The comparison considered six different wind generation scenarios aimed to understand the stochatic \ac{scacopf} solutions during high and low wind instances. The first wind scenario is a 5\% reduction in the wind generation, second scenario is the base case (or no change in the wind generation. Scenarios three to six have 5, 10, 20, and 25 percent increase in wind generation, respectively. The contingency/security constraints consist of three line outages and one generator outage. Comparison of the solutions with respect to generation cost, maximum deviation in real power and per-unit voltage for the six wind scenarios is summarized in Table \ref{tab:validation}. 
It can be observed that for all the scenarios, the generation cost obtained from the proposed approach is consistently lower than the commercial solver by about \$10,000 per scenario. We also calculated the total MW difference between commercial software and \exago solution. It was observed that the total MW difference was less than 0.5\%. 

\begin{table}[!hpt]
  \small
  \centering
    \caption{Comparison of \exago results against reference commercial software (PowerWorld) for different wind generation scenarios. $C_{\mathrm{ref}}$ and $C_{E}$ are cost as estimated by the reference software and ExaGO, respectively, $|\Delta P|_{\mathrm{max}}$ is the maximum active power difference, and $|\Delta V|_{\mathrm{max}}$ is maximum voltage magnitude difference between the reference and ExaGO solutions. }
    \label{tab:validation}
\begin{tabular}{c|c|c|c|c|c}
\toprule
\# &
  \begin{tabular}[c]{@{}c@{}}$C_{\mathrm{ref}}$ \\(\$M)\end{tabular} &
  \begin{tabular}[c]{@{}c@{}}$C_E$ \\(\$M)\end{tabular} &
  \begin{tabular}[c]{@{}c@{}}$C_{\mathrm{ref}} - C_E$ \\(\$k) \end{tabular} &
  \begin{tabular}[c]{@{}c@{}}$|\Delta P|_{\mathrm{max}}$ \\(MW)\end{tabular} &
  \begin{tabular}[c]{@{}c@{}}$|\Delta V|_{\mathrm{max}}$ \\(p.u.)\end{tabular} \\ \midrule
1 & 2.56 & 2.55 & 10.0 & 319.73 & 0.042 \\ 
2 & 2.54 & 2.53 & 10.2 & 319.73 & 0.045 \\ 
3 & 2.53 & 2.52 & 10.4 & 319.73 & 0.048 \\ 
4 & 2.52 & 2.51 & 10.5 & 319.73 & 0.050 \\ 
5 & 2.50 & 2.49 & 10.2 & 267.45 & 0.048 \\ 
6 & 2.49 & 2.48 & 10.4 & 279.49 & 0.050 \\ \bottomrule
\end{tabular}
\end{table}

\begin{figure}[htb]
    \centering
    \includegraphics[width = 3in]{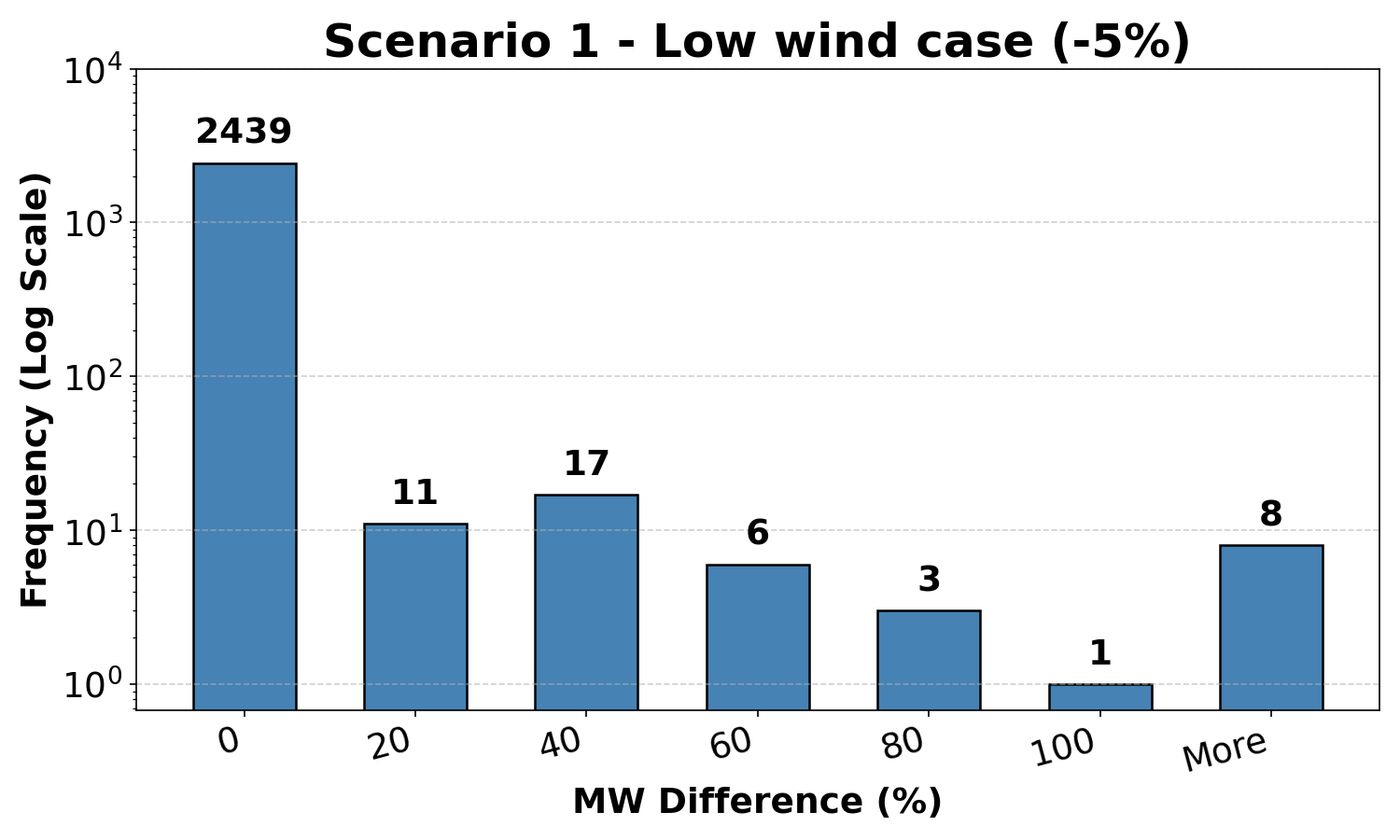}
    \caption{\%MW difference between commercial solver and \exago for scenario 1 (5\% low wind case). }
    \label{fig:sc1_p}
\end{figure}
\begin{figure}[htb]
    \centering
    \includegraphics[width = 3in]{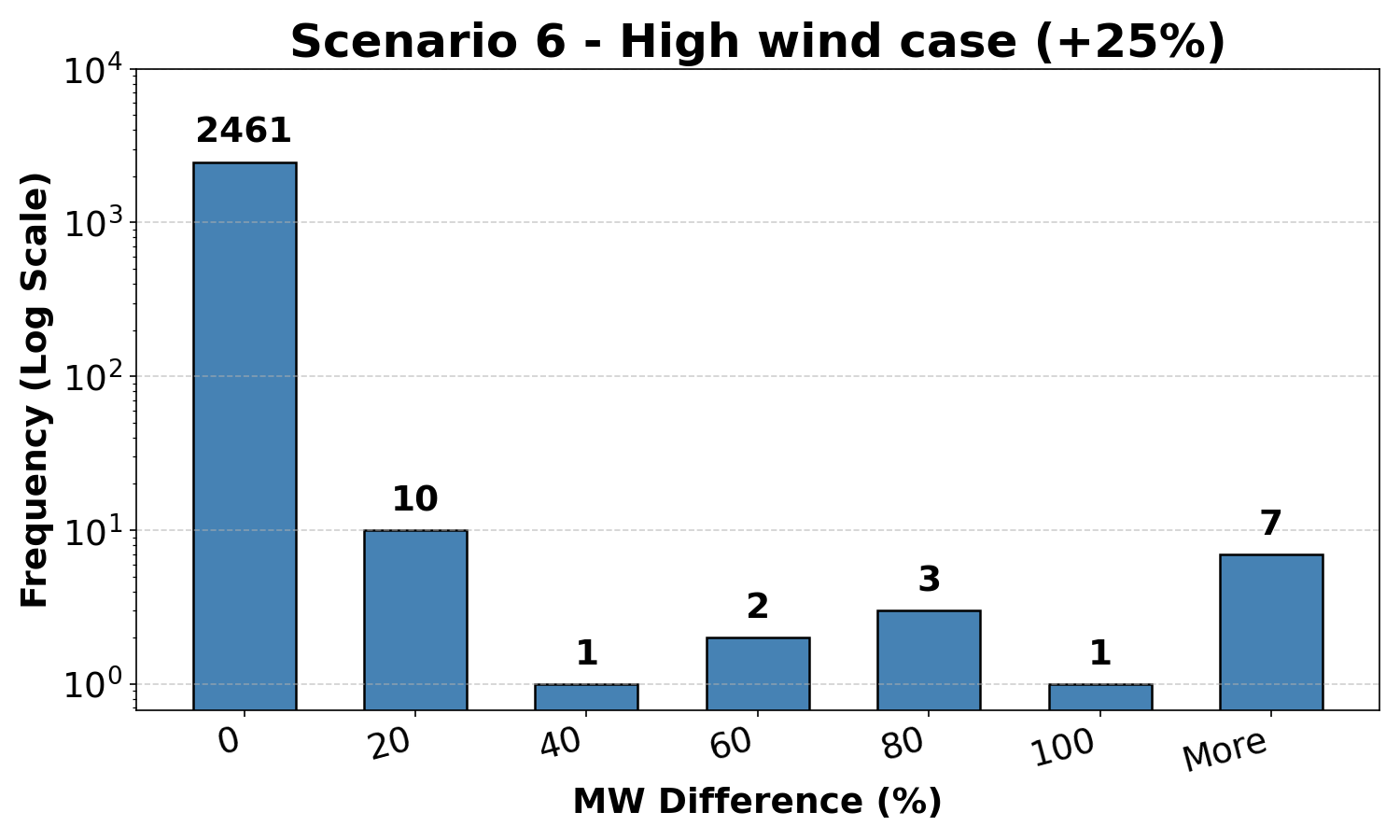}
    \caption{\%MW difference between commercial solver and \exago for scenario 6 (25\% high wind case). }
    \label{fig:sc6_p}
\end{figure}

We also compared the absolute difference of MW output for each generator for each of the six wind scenarios. Such comparison yields a finer statistical measure of the differences. Figures \ref{fig:sc1_p} and \ref{fig:sc6_p} show the differences between the two solutions for the low and high-wind cases. 

We find that more than 98\% generator outputs fall into bin labeled with 0, indicating that \exago and commercial software solutions agree to within prescribed numerical tolerance.
The combined output of generators in all other histogram bins is less than 5\% of the total generation. 
Tables \ref{tab:sc1} and \ref{tab:sc6} provide further details for these cases. 



\begin{table}[!htb]
 \centering
 \small
    \caption{Histogram details of scenario 1.}
    \label{tab:sc1}
\begin{tabular}{r|r|r|r}
\toprule
  \begin{tabular}[c]{@{}c@{}}Bin \\ \% difference\end{tabular} &
  \begin{tabular}[c]{@{}c@{}}\# of \\ generators\end{tabular} &
  \begin{tabular}[c]{@{}c@{}} $|\Delta P|$ \\(MW)\end{tabular} &
  \begin{tabular}[c]{@{}c@{}}$P_{\mathrm{ref}}$ \\(MW)\end{tabular} \\ \midrule
  
diff $~=~~~$       0 &  2439 & 0 & 146041  \\ 
 0 $<$ diff $<~~$ 20 & 11	& 230	& 2063 \\ 
20 $<$ diff $<~~$ 40 &  17	&1115	&3825  \\ 
40 $<$ diff $<~~$ 60 &  6	&218	&471   \\ 
60 $<$ diff $<~~$ 80 &  3	&495	&729  \\ 
80 $<$ diff $<$  100 &  1	&53	&62  \\ 
        diff $>$ 100 &  8	&642	&315  \\  \bottomrule
\end{tabular}
\end{table}

\begin{table}[!h]
 \centering
 \small
    \caption{Histogram details of scenario 6.}
    \label{tab:sc6}
\begin{tabular}{r|r|r|r}
\toprule
  \begin{tabular}[c]{@{}c@{}}Bin \\ \% difference\end{tabular} &
  \begin{tabular}[c]{@{}c@{}}\# of \\ generators\end{tabular} &
  \begin{tabular}[c]{@{}c@{}} $|\Delta P|$ \\(MW)\end{tabular} &
  \begin{tabular}[c]{@{}c@{}}$P_{\mathrm{ref}}$ \\(MW)\end{tabular} \\ \midrule
  
       diff $~=~~~$ 0 &  2461	    &0	&145817  \\ 
 0 $<$ diff $<~~$ 20  & 10 &210	&2815  \\ 
20 $<$ diff $<~~$ 40  & 1	 &644	&2369  \\ 
40 $<$ diff $<~~$ 60  & 2	 &802	&1545   \\ 
60 $<$ diff $<~~$ 80  & 3	 &353	&513  \\ 
80 $<$ diff $<$ 100 & 1	 &0	&0  \\ 
diff $>$ 100 &  7	  &1043	&585  \\  \bottomrule
\end{tabular}
\end{table}

\section{Conclusion}
\label{sec:summary}

We developed stochastic \ac{scacopf} analysis that can process thousands of contingencies and uncertain scenarios and run on machines ranging from laptops to the world's most powerful supercomputer. In this paper we presented demonstration of that capability on 8,192 nodes of Froniter, world's first exascale supercomputer, and we provided an overview of the research that led to that milestone. 

This new computational capability allows for grid planing analyses at unprecedented scales. Our future work will focus on practical applications where advanced computing can make transformational difference. These include generator retirement, line reconductoring, and large load placement studies as a part of long-term planning. The capability demonstrated in this paper will enable these resource adequacy studies to be carried out for interconnection scale grids with thousands of operational scenarios. We also intend to expand the current capability to include multiperiod optimization and capture ramping constraints more accurately. 

\section*{Acknowledgments}

This research used resources of the Oak Ridge Leadership Computing Facility at the Oak Ridge National Laboratory, which is supported by the Advanced Scientific Computing Research programs in the Office of Science of the U.S. Department of Energy under Contract No. DE-AC05-00OR22725.

This research was supported by the Exascale Computing Project (ECP), Project Number: 17-SC-20-SC, a collaborative effort of two DOE organizations—the Office of Science and the National Nuclear Security Administration—responsible for the planning and preparation of a capable exascale ecosystem—including software, applications, hardware, advanced system engineering, and early testbed platforms—to support the nation's exascale computing imperative.




\printbibliography

\end{document}